\documentclass[aps,pre,reprint,superscriptaddress,amsmath,amssymb,floatfix]{revtex4-2}
\usepackage{graphicx}
\usepackage{bm}
\usepackage{booktabs}
\usepackage[colorlinks=true,linkcolor=blue,citecolor=blue,urlcolor=blue]{hyperref}

\newcommand{\dd}{\mathrm{d}}
\newcommand{\ii}{\mathrm{i}}
\newcommand{\Rea}{\operatorname{Re}}
\newcommand{\Ima}{\operatorname{Im}}
\newcommand{\ket}[1]{|#1\rangle}
\newcommand{\braket}[2]{\langle #1|#2\rangle}

\newcommand{\Vw}{V_{\varphi}}

\begin{document}

\title{Emergence of Schr\"odinger eigenstates from a single deterministic trajectory with an internal phase}

\author{J. Montes}
\email{javier.montesm@upm.es}
\affiliation{Grupo de Sistemas Complejos, ETSIME, Universidad Polit\'ecnica de Madrid, Rios Rosas 21, 28003 Madrid, Spain}

\begin{abstract}
Hydrodynamic quantum analogs based on bouncing (walking) droplets have shown that a particle that creates the wave that guides it can display quantized orbits and wavelike statistics. Here we ask how this pilot-wave architecture must be completed for the Schr\"odinger eigenproblem itself to emerge, without postulating a Schr\"odinger-type wave equation, as is done in de Broglie--Bohm theory. We keep a particle, a wave field with exponential memory and a wave force, and we let the particle deposit at each instant a complex wavelet that carries its de Broglie wavelength and an internal phase that accumulates its action. For the harmonic oscillator, we show analytically that, in the long-memory limit, the mean wave of a closed orbit is exactly the Schr\"odinger eigenfunction, and that it only builds up at the energies $(n+\tfrac12)\hbar\omega$. When the wave acts back on the particle, the trajectories lock dynamically onto these states from a broad range of initial conditions. A stationary self-consistent closure of the loop--wave--loop cycle leads, to a good approximation, to a Schr\"odinger equation in a potential that the particle itself modifies through its wave. For the pure quartic oscillator, the eigenfunctions also emerge, with energies given by the Einstein--Brillouin--Keller rule, and we identify higher-order corrections to the accumulated phase that improve the semiclassical resonance energies.
\end{abstract}

\maketitle

\section{INTRODUCTION}

The wave--particle duality was introduced by de Broglie, who associated with every particle an internal periodic phenomenon in harmony with a wave of wavelength $h/p$ \cite{deBroglie1924}. In his double-solution program, the particle was a singularity of a physical wave that guides its motion \cite{deBroglie1927,Bacciagaluppi2009}. This idea was later reformulated by Bohm \cite{Bohm1952}, but in a different way: in his theory the wave obeys the Schr\"odinger equation, which is postulated, and the particle does not create it.

About two decades ago, Couder, Fort and co-workers showed that a millimetric oil droplet bouncing on a liquid bath, vertically vibrated close to (but below) the Faraday threshold, can self-propel due to the interaction with the waves it creates at each bounce \cite{Couder2005}. At each impact the droplet excites a localized standing Faraday wave that decays slowly \cite{Eddi2011,Tadrist2018}, so that the surface stores a memory of the past trajectory, which in turn drives the droplet. These walking droplets (WDs), or walkers, have emulated many phenomena so far thought to be exclusive to the quantum realm, such as single-particle diffraction and interference \cite{CouderFort2006}, although this point has been debated \cite{Andersen2015,Pucci2018,Ellegaard2020}, tunneling \cite{Eddi2009,Tadrist2020}, orbital quantization in rotating frames \cite{Fort2010,Harris2014} and in harmonic potentials \cite{Perrard2014,Perrard2014PRL,Labousse2014,Labousse2016PRE}, self-trapped spinning states \cite{Labousse2016spin}, wavelike statistics in confined geometries \cite{Harris2013,Gilet2014,Gilet2016,Saenz2018}, and wave-mediated correlations between droplets in separate cavities \cite{Papatryfonos2022,Papatryfonos2022Bell,Frumkin2023}.

The theoretical description of this system has followed a hierarchy of models, from the bouncing dynamics \cite{Molacek2013a,Molacek2013b} to the stroboscopic trajectory equation \cite{Oza2013,Oza2014}, and wave-resolving and discrete-time descriptions \cite{Milewski2015,Durey2017,Durey2020}; see Refs.~\cite{Bush2015,Turton2018,BushOza2021} for reviews. These models have revealed that the path memory generates non-Hamiltonian and chaotic dynamics \cite{LaboussePerrard2014}, with intermittent switching between quantized states \cite{Perrard2014PRL} or between distinct modes of motion \cite{Hubert2019}, multistable free states \cite{Bacot2019}, statistics shaped by the mean wave field \cite{Durey2018}, chaotic diffusion of a free particle \cite{Durey2021}, and scattering of walkers by obstacles \cite{Dubertrand2016}. In one dimension, the trajectory equation with exponential memory reduces, for a sinusoidal wave form, to Lorenz-like systems \cite{Valani2022,Valani2022tilted,Valani2023}, while in a harmonic potential, in the low-memory regime, pilot-wave models and related self-excited oscillators display a countably infinite set of coexisting quantized limit cycles (megastability), selected by the balance between the energy supplied and dissipated over each orbit \cite{LopezValani2024,LopezValani2024b,LopezValani2025}. Moreover, it has been shown that the force responsible for orbital quantization originates from the waves excited near stationary points of the past trajectory \cite{Blitstein2024}.

In previous works, we studied the dynamics of a walker in a chaotic quartic potential \cite{Montes2017,Montes2019,Montes2021}. We showed that the mean wave created by a walker moving on a periodic orbit exhibits clear nodal patterns, produced by constructive interference, only at specific values of the memory parameter, and that these orbits fulfill a Bohr--Sommerfeld-like quantization condition \cite{Montes2021}. However, the corresponding quantization constant, which plays the role of the Planck constant, was found to be constant only asymptotically, in the limit of large memory, and the mean waves and the quantum eigenfunctions could only be compared after a suitable rescaling of the lengths. Indeed, in the WD system the wave is real, its wavelength is fixed by the bath (Faraday's wavelength) and not by the particle momentum, and the quantized states are not the eigenstates of a Schr\"odinger operator. Similarly, the time-averaged pilot wave of the megastable orbits of a walker in a harmonic potential has been used to define wave functions, which resemble those of a particle in a box \cite{LopezValani2025}; since their wavelength is again fixed by the bath, they are not the Hermite functions of the oscillator. Other approaches have instead postulated the wave equation: Andersen \emph{et al.}~\cite{Andersen2015,Bohr2016} introduced a Schr\"odinger equation with a source term located at the particle, which is in turn guided by the wave, while hydrodynamic pilot-wave field theories use a Klein--Gordon field with a Compton-frequency source \cite{Dagan2020,Darrow2024}, which reduces to Bohmian mechanics in the nonrelativistic limit for a particular coupling \cite{Darrow2025}, and a shallow-water analog of a real form of the Schr\"odinger equation reproduces the quantum statistics in potential wells \cite{Ceausu2024}.

\begin{figure*}[t]
  \includegraphics[width=\textwidth]{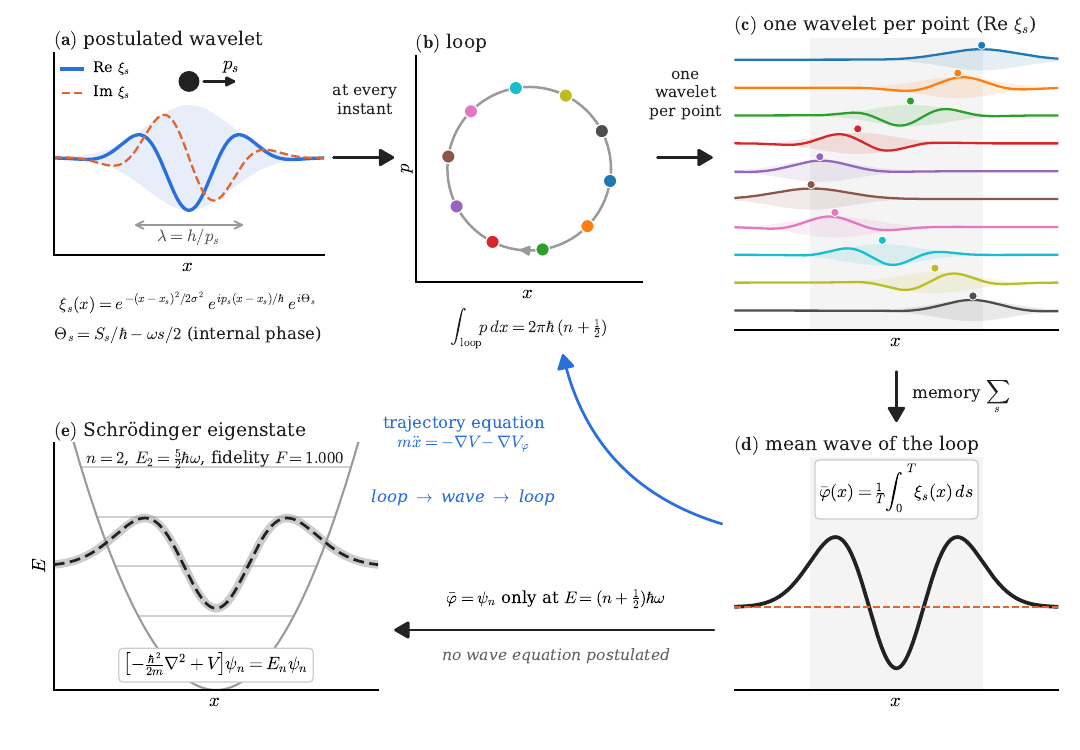}
  \caption{Summary of the model and of the main result, computed exactly for the harmonic oscillator and the loop of energy $E=5/2\,\hbar\omega$. (a) Wavelet postulated in this work [Eq.~\eqref{eq:wavelet}], which the particle (black dot) deposits at every instant on the medium: a Gaussian envelope (shaded), a plane wave with the local de Broglie wavelength $h/p_s$, and the internal phase $\Theta_s$ of the particle, which accumulates its action. (b) Closed orbit (loop) of the particle in phase space; ten points are highlighted with different colors. (c) Real part of the wavelets deposited at each of the points in (b), with the same colors; the dots mark the position of the particle, and the gray band the classically allowed region. (d) Mean wave of the loop, obtained by superimposing the wavelets created along the whole orbit (black: real part; orange dashed: imaginary part). This wave modifies the potential in which the particle moves and drives it through Eqs.~\eqref{eq:newton} and \eqref{eq:Vpsi} (blue arrow), closing the loop--wave--loop cycle. (e) For this prescribed loop and in the long-memory limit, the mean wave (black dashed) coincides, up to normalization, with the Schr\"odinger eigenfunction $\psi_2$ (thick gray), with fidelity $F=1.000$, shown on top of the harmonic potential and its quantum levels. This only happens at the energies $E_n=(n+\frac12)\hbar\omega$, although no wave equation has been postulated.}
  \label{fig:graphical}
\end{figure*}

The question that we address in this paper is then the following: \emph{what must be the wave created by the particle for the Schr\"odinger eigenproblem itself to emerge from a single deterministic trajectory, without postulating any wave equation?} This question lies at the heart of the field of hydrodynamic quantum analogs (HQAs), whose long-term goal is to complete the program initiated by de Broglie with a realist, wave-driven particle dynamics that does not rely on a postulated Schr\"odinger equation, as Bohmian mechanics does. In this context, a generalized pilot-wave framework has been proposed \cite{Turton2018,BushOza2021}, which retains the essential ingredients of the hydrodynamic system while relaxing the constraints of its specific experimental realization, and which has allowed the exploration of pilot-wave dynamics beyond the reach of the laboratory \cite{Dagan2020,Darrow2024,Durey2021,Valani2022,LopezValani2024b}. We follow here the same philosophy. That is, we do not aim at a one-to-one correspondence with the droplet experiments, but we keep the minimal structure of the WD system, i.e., a particle, a standing wave with exponential memory, and a force exerted by the wave, and we only change the shape of the wave created at each instant and, accordingly, the way in which the particle reads it. This wavelet is now complex, it has the local de Broglie wavelength, and its phase is given by an internal phase of the particle, which accumulates its action, in the spirit of de Broglie's internal periodic phenomenon. The only constant with dimensions of action in the model is the one that converts the action of the particle into this phase. We take it as the unit of action, so that it plays no explicit role in the dynamics, and it only needs to be identified with $\hbar$ when dimensions are restored, which fixes the scale at which the model describes quantum systems. Our strategy follows the loops of the WD experiments. First, we postulate the shape of the wavelet and the equation of motion of the particle. Second, we study the mean wave created by closed orbits (loops) in phase space. Third, we demand that the loop creates a wave that, in turn, regenerates the same loop. We apply this program to the harmonic and quartic oscillators. The whole scheme is summarized in Fig.~\ref{fig:graphical}.

The paper is organized as follows. In Sec.~\ref{sec:theory} we describe the model and the quantization of loops. Next, we present in Sec.~\ref{sec:results} the results for the harmonic oscillator, including the analytical solution, the self-consistent dynamics and its stationary state, and for the quartic oscillator. In this section, we also discuss the role played by the medium. Finally, we summarize our conclusions and outlook in Sec.~\ref{sec:conclusions}. The derivations and the numerical details are given in the Appendices.

\section{THEORY}\label{sec:theory}

\subsection{From walking droplets to a generalized pilot-wave model}

The horizontal dynamics of a WD is customarily described in a stroboscopic fashion by Newton's second law \cite{Oza2013,Montes2021},
\begin{equation}
  m\ddot{\mathbf q}+D\dot{\mathbf q}=-\nabla V(\mathbf q)-mg\nabla h(\mathbf q,t),
\end{equation}
where $m$ is the mass of the droplet, $D$ a friction coefficient, $V$ the external potential and $h$ the height of the surface wave, which is given by the superposition of the waves created at all previous bounces,
\begin{equation}
  h(\mathbf q,t)\propto\int_{-\infty}^{t}J_0\big(k_F|\mathbf q-\mathbf q_p(s)|\big)\,e^{-(t-s)/T_M}\,\dd s .
  \label{eq:WDwave}
\end{equation}
Here $J_0$ is the Bessel function of the first kind, $k_F=2\pi/\lambda_F$ the Faraday wave number and $T_M$ the memory time, which diverges as the Faraday threshold is approached. Notice that the wave created at each bounce, $J_0$, is real, and that its wavelength $\lambda_F$ is the same for all bounces, independently of the velocity of the droplet.

In this work we consider the one-dimensional motion of a particle of mass $m$ in a potential $V(x)$, and we replace the Bessel function in Eq.~\eqref{eq:WDwave} by the complex wavelet
\begin{equation}
  \xi_s(x)=\exp\!\Big[-\frac{(x-x_s)^2}{2\sigma^2}+\frac{\ii\,p_s(x-x_s)}{\hbar}+\ii\Theta_s\Big],
  \label{eq:wavelet}
\end{equation}
created at the instant $s$ by the particle at position $x_s$ with momentum $p_s$. Here and in what follows, $s$ denotes the instant at which a wavelet was emitted, and $t$ the present time, so that the medium at time $t$ contains the wavelets emitted at all previous instants $s\le t$. This wavelet has three ingredients [see Fig.~\ref{fig:graphical}(a)]. First, a Gaussian envelope of width $\sigma=\sqrt{\hbar/m\omega}$, which localizes the wave around the particle. Second, a plane wave with the local de Broglie wavelength $h/p_s$, which plays the role of the Faraday wavelength but now changes with the momentum. And third, the internal phase of the particle,
\begin{equation}
  \Theta_s=\frac{S_s}{\hbar}-\frac{\omega s}{2},\qquad S_s=\int_0^s\frac{p^2}{m}\,\dd s',
  \label{eq:phase}
\end{equation}
which accumulates the action along the trajectory, in harmony with the wave as proposed by de Broglie. The second term is a Gouy--Maslov phase \cite{Maslov1981}, which adds $-\pi$ per period of the motion. This topological correction, related to the conjugate points of the trajectory, is essential in the semiclassical quantization of the action \cite{Vergel2022,Arranz2023,Montes2024}; here it is distributed uniformly in time. We include it as a physical hypothesis, motivated by semiclassical quantization, rather than derive it from the dynamics.

As in the WD system, the wavelets are superimposed on a medium with exponential memory $\tau$,
\begin{equation}
  \varphi(x,t)=\int_{-\infty}^{t}\xi_s(x)\,e^{-(t-s)/\tau}\,\dd s ,
  \label{eq:memory}
\end{equation}
which we call the mean wave. Differentiating with respect to $t$ with the Leibniz rule (Appendix~\ref{app:leibniz}), Eq.~\eqref{eq:memory} takes the equivalent differential form
\begin{equation}
  \partial_t\varphi(x,t)=\xi_t(x)-\frac{\varphi(x,t)}{\tau}.
  \label{eq:memorydiff}
\end{equation}
That is, the mean wave evolves continuously in time: it is fed at each instant by the wavelet that the particle emits at its current position, with its current momentum and internal phase, and it relaxes with the memory time $\tau$. Its evolution is therefore generated by the trajectory, in symbiosis with it. Finally, the particle is driven by the external potential and by the potential created by the wave,
\begin{align}
  m\ddot x&=-\nabla V(x)-\nabla\Vw(x,t),
  \label{eq:newton}\\
  \Vw(x,t)&=\frac{\kappa}{\tau}\Rea\!\big[\varphi(x,t)\,e^{-\ii\Theta_t}\big],
  \label{eq:Vpsi}
\end{align}
where $\kappa$ measures the strength of the coupling and the gradient acts on $x$ at fixed $t$. Equivalently, the particle moves in the effective potential $V+\Vw$, which it modifies as it moves through the wave that it has created. Notice that the particle reads the wave in the frame of its own internal phase, i.e., it emits and receives with the same internal oscillation. This is the dynamical counterpart of de Broglie's harmony of phases \cite{deBroglie1924}: the particle only responds to the part of the wave that oscillates in phase with it. We have also tested the choices $\Vw\propto\Rea\varphi$ and $\Vw\propto|\varphi|^2$, which do not lead to quantization.

Equations~\eqref{eq:wavelet}--\eqref{eq:Vpsi} keep the architecture of the hydrodynamic pilot-wave system, namely a particle, a wave field with exponential memory and a wave force, which has proven to be a remarkably rich source of quantum-like behavior \cite{Bush2015,BushOza2021}, and complete it with a wavelet that carries the de Broglie wavelength and the internal phase of the particle. In the spirit of the generalized pilot-wave framework \cite{Turton2018,BushOza2021}, our aim is to determine how this architecture must be completed to obtain a de Broglie--Bohm-type quantum mechanics in which the Schr\"odinger equation is not postulated but emerges from the dynamics of the particle. In Bohmian mechanics the particle is guided by a wave that it does not create and whose equation must be postulated \cite{Bohm1952}, which is arguably its least satisfactory feature; here, as in de Broglie's double-solution program, the particle creates its own wave.

Equations~\eqref{eq:wavelet}--\eqref{eq:Vpsi} then define the model. Let us remark that no Schr\"odinger-type wave equation or spatial propagation operator is used: the only dynamical law is Newton's equation for the particle, while the wave is the memory of the past trajectory, as in the WD system, and Eq.~\eqref{eq:memorydiff} contains no spatial derivatives. As in the hydrodynamic system, the particle--wave system is not conservative: the emission and the relaxation of the wave are effective mechanisms of the medium, and we do not construct a Hamiltonian dynamics for the joint particle--field system. Hereafter, we use units $m=\hbar=\omega=1$ for the harmonic oscillator, so that lengths are given in units of $\sqrt{\hbar/m\omega}$, energies in units of $\hbar\omega$, and times in units of $1/\omega$. We keep $\hbar$ in the formulas only to make the dimensions apparent.

Before going further, it is worth mentioning that the complex character of the wavelet is essential. Indeed, real wavelets, such as $\cos[k_0(x-x_s)]$ with a fixed wave number, which mimic the Faraday wave, carry no phase that distinguishes one energy from another, so that they cannot produce a discrete spectrum through the interference mechanism considered here (Appendix~\ref{app:real}); their mean waves have fidelities of only $\approx0.2$ with the Schr\"odinger eigenfunctions.

\subsection{Quantization of loops}

Let us consider now a closed orbit (loop) $\Gamma$ in phase space, of period $T$. Since the wavelet only depends on $(x_s,p_s,\Theta_s)$ and the internal phase gains a fixed amount in each period,
\begin{equation}
  \Delta\Theta=\Theta_{s+T}-\Theta_s=\frac1\hbar\oint_\Gamma p\,\dd x-\frac{\omega T}{2}=\frac1\hbar\oint_\Gamma p\,\dd x-\pi ,
\end{equation}
where the last equality holds when $\omega T=2\pi$, i.e., for the prescribed classical loops of the harmonic oscillator and, with $\omega(E)=2\pi/T(E)$, of the quartic oscillator and of the stationary closure of Sec.~\ref{sec:fixed}. For loops deformed by the back-action, the phase must be evaluated with their actual period. The memory integral \eqref{eq:memory} becomes a geometric series over the periods (Appendix~\ref{app:geom}),
\begin{equation}
  \varphi(x,t)=\frac{B_\tau(x,t)}{1-e^{-T/\tau-\ii\Delta\Theta}},\quad B_\tau=\int_{t-T}^{t}\!\xi_s\,e^{-(t-s)/\tau}\dd s .
  \label{eq:geom}
\end{equation}
Several comments are in order. First, the wave is large only when $\Delta\Theta$ is a multiple of $2\pi$, i.e., when
\begin{equation}
  \oint_\Gamma p\,\dd x=2\pi\hbar\big(n+\tfrac12\big),\qquad n=0,1,2,\ldots
  \label{eq:EBK}
\end{equation}
Otherwise, the waves created in successive periods interfere destructively. This is the Einstein--Brillouin--Keller (EBK) quantization rule \cite{Keller1958,Stone2005,Brack1997}, which here emerges from the coherent superposition of the wavelets, as happened in our previous work with the WDs \cite{Montes2021}, but now with a single, universal action scale. Second, a closed orbit by itself does not quantize anything, since in one dimension all energies give closed orbits; what quantizes is the requirement that the loop must regenerate a non-vanishing wave. And third, this suggests a program, \emph{loop $\to$ wave $\to$ loop}: a loop is admissible if (a) it fulfills Eq.~\eqref{eq:EBK}, (b) its mean wave is well defined, and (c) this wave, acting through Eqs.~\eqref{eq:newton} and \eqref{eq:Vpsi}, regenerates the same loop.

It is important to stress that this program is not an alternative to the time evolution of the model, but a description of its long-time state. In the full dynamics, Eqs.~\eqref{eq:wavelet}--\eqref{eq:Vpsi}, the particle starts from given initial conditions and without any wave. After a transient, in which the particle and the wave adapt to each other, the motion settles onto an attractor, which, as shown in Sec.~\ref{sec:locking}, is a loop whose mean wave regenerates the same loop. Accordingly, we study the problem at the levels summarized in Table~\ref{tab:protocol}: (I) the wave created by a prescribed loop without back-action ($\kappa=0$), which tells us which loops can sustain a wave, and (II) the full self-consistent dynamics, from the initial conditions to the locked state. In addition, (III) we consider a simpler stationary closure of the cycle, in which time and memory are eliminated, as in our previous work with WDs \cite{Montes2021}.

\begin{table}[t]
\caption{Levels of description of the loop--wave--loop cycle, and magnitudes calculated in each step. Levels I and II correspond to the model of Eqs.~\eqref{eq:wavelet}--\eqref{eq:Vpsi}, without and with back-action; level III is an alternative stationary closure (Sec.~\ref{sec:fixed}), in which $U=V+W$, with $W=C|\bar\varphi|^2$, is the effective potential of Eq.~\eqref{eq:U}.}
\label{tab:protocol}
\begin{ruledtabular}
\begin{tabular}{clc}
Step & Task & Result\\
\hline
\multicolumn{3}{c}{I. WAVE OF A PRESCRIBED LOOP ($\kappa=0$)}\\
1 & Integration of a classical orbit of energy $E$ & $x_s,p_s,S_s,T$\\
2 & Superposition of the wavelets, Eq.~\eqref{eq:geom} & $\varphi(x;E)$\\
3 & Scan in $E$: resonances and fidelities & $E_n$, $F_n$\\
\multicolumn{3}{c}{II. SELF-CONSISTENT DYNAMICS}\\
4 & Integration of Eqs.~\eqref{eq:memorydiff}--\eqref{eq:Vpsi} & $x(t),p(t),\varphi$\\
5 & Final energy and wave & $E_\infty$, $F$\\
\multicolumn{3}{c}{III. STATIONARY CLOSURE ($\tau\to\infty$)}\\
6 & Loop in $U=V+W$ fulfilling Eq.~\eqref{eq:EBK} & $\Gamma$, $E$\\
7 & Mean wave of the loop and $W=C|\bar\varphi|^2$ & $\bar\varphi$, $W$\\
8 & Iteration of steps 6--7 until convergence & $\Gamma^*,\bar\varphi^*$\\
\end{tabular}
\end{ruledtabular}
\end{table}

\section{RESULTS AND DISCUSSION}\label{sec:results}

\subsection{Harmonic oscillator: exact eigenstates from a loop}\label{sec:HO}

We consider first the harmonic oscillator, $V=x^2/2$, along the classical orbit $x_s=a\cos s$, $p_s=-a\sin s$, with $a=\sqrt{2E}$ (level I in Table~\ref{tab:protocol}). In this case the mean wave can be computed analytically (Appendix~\ref{app:exact}). Since we want to compare it with the quantum eigenstates, we decompose it on the Hermite functions $\psi_m$, which are the eigenfunctions of the Schr\"odinger operator of the oscillator. Let us stress that this is only a choice of basis to analyze the wave, as a Fourier analysis would be, and not an ingredient of the dynamics: the Hermite functions form a complete orthonormal basis, and they are particularly convenient here because the wavelet \eqref{eq:wavelet} is, up to a phase, a coherent state centered at the position of the particle, whose Hermite components are known in closed form. One then obtains, without any approximation,
\begin{equation}
  \varphi(x,t)=\pi^{1/4}\sum_m c_m\,\psi_m(x)\,\frac{e^{\ii\delta_mt}}{1/\tau+\ii\delta_m},
  \label{eq:exact}
\end{equation}
with $c_m=e^{-E/2}E^{m/2}/\sqrt{m!}$ and $\delta_m=E-(m+\tfrac12)$. That is, each eigenfunction behaves as a damped oscillator driven with a detuning $\delta_m$. When the energy of the loop is $E=n+\tfrac12$, the component $m=n$ is resonant and its amplitude is $\tau$ times larger than that of the rest. As a consequence, the mean wave is the Schr\"odinger eigenfunction $\psi_n$, with a fidelity $1-O(\tau^{-2})$ given by a closed formula [Eq.~\eqref{eq:fidelity}].

\begin{figure}[t]
  \includegraphics[width=\columnwidth]{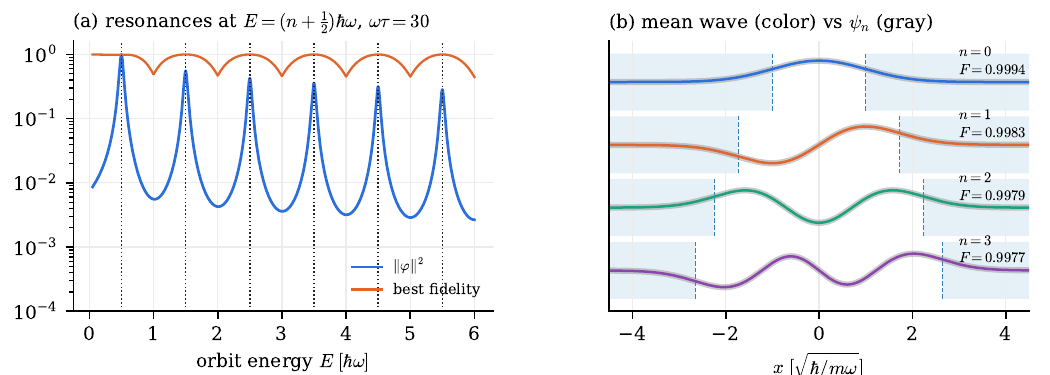}
  \caption{Harmonic oscillator with prescribed classical loops, $\omega\tau=30$. (a) Norm $\|\varphi\|^2$ of the mean wave, normalized to its maximum in the scan (blue), and best fidelity with any quantum eigenfunction (orange) as a function of the energy of the loop. The vertical dotted lines mark the quantum energies $E_n=(n+\frac12)\hbar\omega$. (b) Mean waves at the resonances (color), after removing a global phase, compared with the eigenfunctions $\psi_n$ (gray), for $n=0$--3. The blue shaded areas mark the classically forbidden regions, delimited by the turning points (vertical dashed lines).}
  \label{fig:resonance}
\end{figure}

Figure~\ref{fig:resonance} shows the results. As can be seen in panel (a), the norm of the mean wave exhibits sharp peaks at the energies $E_n=(n+\tfrac12)\hbar\omega$, where the fidelity with $\psi_n$ is maximum. Notice that neither the Schr\"odinger equation nor its spectrum has been imposed: both emerge as the resonances of the wave created by the loop. Moreover, in the limit $\tau\to\infty$ a single loop already gives $\psi_n$ exactly [see Fig.~\ref{fig:graphical}(d) and \ref{fig:graphical}(e)], since the average over one period cancels all components $m\neq n$.

This result is closely related to some known mathematical facts. On the one hand, it is the dynamical counterpart of the representation of the number states as superpositions of coherent states on a circle \cite{Janszky1993}, where the circle is now the orbit of the particle and the weights are given by its internal phase. On the other hand, a superposition of Gaussian wave packets carrying the phase of the classical action along classical trajectories is the basis of the frozen-Gaussian and Herman--Kluk semiclassical propagators \cite{Heller1981,HermanKluk1984}, which explains why the construction becomes semiclassical outside the harmonic oscillator (Sec.~\ref{sec:quartic}). The novelty here is not the identity itself, but the fact that the wave is generated by the particle as the memory of its own trajectory, without any propagator or wave equation, that the levels are selected by a resonance of this memory, and that, as shown below, the wave drives the particle back onto the same loops. The mean waves at the resonances are shown in panel (b), where it can be seen that they coincide with the quantum eigenfunctions, with fidelities larger than 0.997 for $\omega\tau=30$. Notice also that, as in the WD case \cite{Montes2021}, a small part of the mean wave enters the classically forbidden region, here exactly as in quantum mechanics.

Each ingredient of the wavelet plays a specific role. Without the internal phase there is no discrete spectrum. Without the de Broglie plane wave, the shape of the mean waves degrades rapidly with $n$. Without the Gouy--Maslov term in Eq.~\eqref{eq:phase}, the resonances move to $E=n\hbar\omega$, i.e., the zero-point energy is lost. Finally, the fidelity is maximum precisely when the width of the envelope is $\sigma=\sqrt{\hbar/m\omega}$. We have also checked that a Maslov phase introduced as jumps of $-\pi/2$ at the turning points gives the correct spectrum, but with lower fidelities (0.89--0.985).

A natural question is to what extent the wavelet is tuned to the potential, since both $\sigma$ and the Gouy rate in Eq.~\eqref{eq:phase} contain the frequency $\omega$. First, the positions of the resonances only depend on the phase gained per period, $\Delta\Theta$, so that the spectrum is independent of $\sigma$, which only affects the shape of the mean wave. Second, the Gouy--Maslov phase can be implemented in a strictly local way, as phase jumps of $-\pi/2$ at the turning points ($p=0$), as just mentioned, which gives the same spectrum without any reference to $\omega$. Therefore, the selection of the energies $(n+\frac12)\hbar\omega$ relies only on local properties of the trajectory, namely its action and its turning points, while the knowledge of $\omega$ only improves the shape of the eigenfunctions.

\subsection{Self-consistent dynamics}\label{sec:locking}

Let us now consider the full dynamics (level II in Table~\ref{tab:protocol}), in which the particle creates the wave and the wave drives the particle. In the harmonic oscillator this problem can be reduced exactly to a set of ordinary differential equations by expanding the wave in Hermite functions, $\varphi=\sum_ma_m(t)\psi_m(x)$ (Appendix~\ref{app:exact}). We have integrated these equations for 49 particles with initial energies between 0.1 and 6, initially at rest at their turning point and without any wave, for $\omega\tau=20$ and $\kappa=0.3$. Since the simulations start at $t=0$, the lower limit of Eq.~\eqref{eq:memory} is replaced by 0.

\begin{figure*}[t]
  \includegraphics[width=\textwidth]{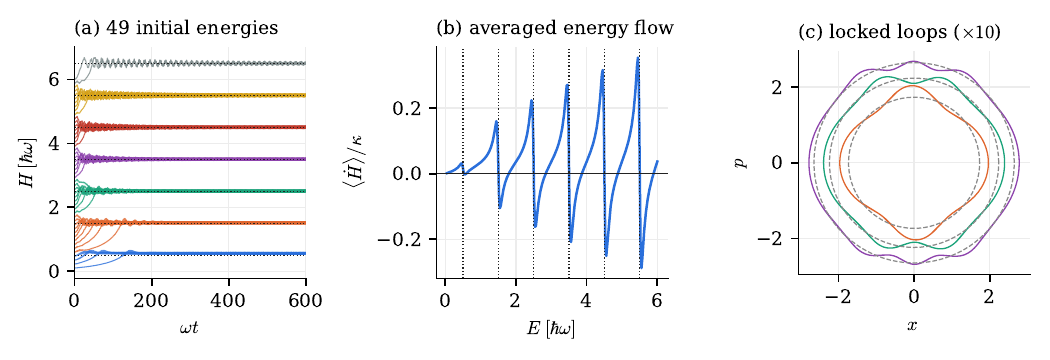}
  \caption{Self-consistent dynamics for the harmonic oscillator, with $\omega\tau=20$ and $\kappa=0.3$. (a) Time evolution of the mechanical energy for 49 particles with different initial energies, colored according to their final level. The horizontal dotted lines mark the quantum energies $(n+\frac12)\hbar\omega$. (b) Averaged energy flow of Eq.~\eqref{eq:flow} computed along prescribed classical orbits. (c) Locked orbits in phase space for $n=1$, 2, and 3, with the deviation from the classical circle (dashed) magnified 10 times.}
  \label{fig:locking}
\end{figure*}

The results are shown in Fig.~\ref{fig:locking}(a). After a transient, all these trajectories are attracted to orbits with energies $E=0.56$, 1.52, 2.51, 3.51, 4.51, 5.51, and 6.51, and the corresponding waves are the eigenfunctions $\psi_n$ with fidelities larger than 0.994. The small deviation from $n+\tfrac12$ is a finite-coupling effect, as shown in Table~\ref{tab:tau}: it decreases with the memory $\tau$ and, for long memory, it saturates at a value roughly proportional to $\kappa$, while the fidelity of the wave approaches unity. Indeed, additional simulations with $0.025\le\kappa\le0.3$ and $20\le\omega\tau\le160$ are well described, in the explored range, by the empirical fit $E^*_n-E_n\simeq A_n\kappa+B_n/\tau^2$, with $A_0=0.13$, $B_0=11$, $A_1=0.040$, and $B_1=2.1$ (maximum deviations of 0.005 and 0.0002, respectively). The term in $\tau^{-2}$ is the shift of the zeros of the averaged energy flow discussed below, while the term in $\kappa$ comes from the deformation of the orbit by the wave force. Therefore, the data support that the exact levels are recovered when $t\to\infty$ first, then $\tau\to\infty$ and finally $\kappa\to0$; the order matters, since for $\tau\to\infty$ at finite time the wave $\varphi/\tau$ has no time to build up, and for $\kappa=0$ there is no back-action. Notice also that for short memory ($\omega\tau=10$) we have not observed locking onto the ground state for the conditions tested: the particle locks onto the first excited level.

\begin{table}[t]
\caption{Mechanical energy of the locked orbits and fidelity of the corresponding wave with $\psi_n$, for particles initially at the energy $n+\frac12$, as a function of the memory $\tau$ and the coupling $\kappa$. Asterisk: the particle locks onto $n=1$.}
\label{tab:tau}
\begin{ruledtabular}
\begin{tabular}{cccccc}
$\kappa$ & $\omega\tau$ & $n=0$ & $n=1$ & $n=2$ & $n=3$\\
\hline
0.3 & 20 & 0.5615 & 1.5171 & 2.5114 & 3.5088\\
0.3 & 40 & 0.5441 & 1.5133 & 2.5085 & 3.5065\\
0.3 & 80 & 0.5410 & 1.5122 & 2.5077 & 3.5059\\
0.1 & 10 & 1.5258$^*$ & 1.5258 & 2.5184 & 3.5151\\
0.1 & 20 & 0.5410 & 1.5090 & 2.5063 & 3.5051\\
0.1 & 40 & 0.5186 & 1.5051 & 2.5034 & 3.5026\\
0.1 & 80 & 0.5147 & 1.5042 & 2.5027 & 3.5021\\
\hline
\multicolumn{2}{c}{$F$ ($\kappa=0.1$, $\omega\tau=80$)} & 0.9998 & 0.9998 & 0.9997 & 0.9997\\
\end{tabular}
\end{ruledtabular}
\end{table}

This locking is robust in a wide range of parameters ($0.025\le\kappa\le0.3$ and $20\le\omega\tau\le160$ for all levels, and down to $\omega\tau=10$ for $n\ge1$), while for $\kappa\gtrsim1$ the motion becomes irregular.

\begin{figure}[t]
  \includegraphics[width=\columnwidth]{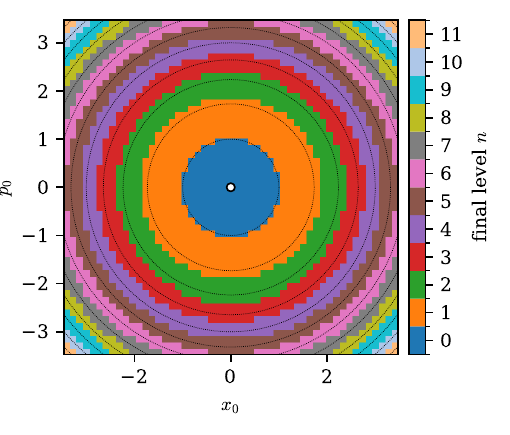}
  \caption{Basins of attraction of the self-consistent dynamics for the harmonic oscillator, with $\omega\tau=20$ and $\kappa=0.3$. Each pixel is an initial condition $(x_0,p_0)$, without any initial wave, colored according to the level $n$ onto which the particle locks at $\omega t=1500$. The open circle marks the unstable fixed point at the origin, and the dotted circles the classical orbits with the quantum energies $(n+\frac12)\hbar\omega$, shown for reference.}
  \label{fig:basins}
\end{figure}

To check the robustness of the locking with respect to the initial conditions, we have integrated the dynamics for a grid of $51\times51$ initial conditions $(x_0,p_0)\in[-3.4,3.4]^2$, without any initial wave, for $\kappa=0.3$ and $\omega\tau=20$. The results are shown in Fig.~\ref{fig:basins}. All the initial conditions lock onto one of the levels $n=0$--11, with $|E-(n+\frac12)|<0.07$ and fidelities $F\ge0.97$, except the origin, $x_0=p_0=0$. This point is a fixed point of the dynamics by symmetry: the wavelet emitted there is even, and so is the wave, whose gradient vanishes at the origin, as does the harmonic force. However, it is unstable: initial displacements as small as $x_0=10^{-3}$ lock onto the ground level. The basins of attraction are concentric annuli in phase space, so that the final level is essentially determined by the initial energy, with boundaries between the basins of the levels $n$ and $n+1$ at $E_0\simeq n+0.8$ for $n\ge1$, and at $E_0\simeq0.5$ for $n=0$. The basins do not change when the integration time is increased from $\omega t=600$ to 1500. Let us remark that this map tests the robustness of the locking for an initially empty field, and not its stability against arbitrary perturbations of the field, which would require a Floquet analysis of the full system.

The origin of this locking can be understood by computing the energy supplied by the wave to the particle. Averaging over time, one obtains (Appendix~\ref{app:flow})
\begin{equation}
  \langle\dot H\rangle=\kappa\Big[\tau^{-1}\langle1-\Rea Z\rangle+\big\langle\big(p^2-\tfrac12\big)\Ima Z\big\rangle\Big],
  \label{eq:flow}
\end{equation}
where $H=p^2/2+V$ is the mechanical energy and $Z=\tau^{-1}\varphi(x_t,t)e^{-\ii\Theta_t}$ is the wave seen by the particle at its own position and in the frame of its internal phase. The first term describes the balance between emission and forgetting: at each instant the particle deposits a wavelet whose value at its position, in its own frame, is exactly 1, while the existing wave decays at the rate $1/\tau$. The second term arises from the rotation of the internal phase, at the rate $\dot\Theta=p^2-\frac12$, which converts the part of the wave in quadrature with the particle into potential, and it supplies or extracts energy depending on whether the wave leads or lags behind the internal phase. This energy flow, computed along prescribed classical loops, is shown in Fig.~\ref{fig:locking}(b). Notice that it has a dispersive profile around each resonance, with stable zeros at $E=0.530$, 1.505, 2.504, 3.503, 4.503, and 5.503 for $\omega\tau=20$, which approach $n+\frac12$ approximately as $\tau^{-2}$: the wave supplies energy to the particle below each level and extracts it above, which is the signature of a phase locking between the internal phase of the particle and the wave. This is the same energy self-balance that selects the quantized orbits of walkers in a harmonic potential \cite{LopezValani2025}, here with the internal phase setting the energies at which the balance holds.

The locked trajectories are shown in phase space in Fig.~\ref{fig:locking}(c). They are closed orbits with $2(n+1)$ small ripples per period, whose relative amplitudes are 3\%, 1.2\%, 0.7\%, 0.5\%, and 0.4\% for $n=0$--4. Moreover, the potential created by the wave is $\Vw(x,t)\simeq A\cos[\Theta(t)+\chi]\,\psi_n(x)$, i.e., the eigenfunction itself, oscillating in time with the internal phase of the particle (between 98\% and 99.9\% of $\Vw$ is proportional to $\psi_n$ at every instant). Notice that, at resonance, the mean wave itself is a stationary pattern [Eq.~\eqref{eq:exact} with $\delta_n=0$], while the potential that it creates oscillates in time because the particle reads it in the frame of its internal phase. Let us remark that these loops are attractors of the full dynamics. Indeed, if the mean wave is frozen and the particle is released on the loop, it remains in a band of the size of the ripples with the same energy (within 0.2\%), but the exact loop requires the live wave, which keeps the internal phase locked. The locked state is therefore a loop whose wave regenerates the same loop, i.e., a realization of the loop--wave--loop program reached dynamically.

\subsection{Stationary state: the loop--wave--loop fixed point}\label{sec:fixed}

Let us consider finally a stationary closure of the loop--wave--loop cycle (level III in Table~\ref{tab:protocol}), in which time and memory are eliminated and the loop and its wave are sought directly as a fixed point of the cycle. This stationary formulation is the one used in our previous work with WDs \cite{Montes2021}. In the limit $\tau\to\infty$, the memory reduces to two conditions (Appendix~\ref{app:geom}): the loop must fulfill Eq.~\eqref{eq:EBK}, and its wave becomes the mean wave over one period, $\bar\varphi=T^{-1}\oint\xi_s\,\dd s$, which is also the wave created by an ensemble of particles uniformly distributed in time along the loop. On the other hand, a stationary potential created by the wave cannot depend on time, nor on the global phase of $\bar\varphi$, which is arbitrary. The simplest choice with these properties is the intensity of the wave, $W(x)=C|\bar\varphi(x)|^2$, with $\bar\varphi$ normalized to unity and $C$ a coupling constant that can be positive or negative, which was also used in Ref.~\cite{Montes2021}. Let us stress that this closure is not derived from the dynamics of Eqs.~\eqref{eq:newton} and \eqref{eq:Vpsi}: the potential $\Vw$ oscillates with the internal phase of the particle, and its time average does not reduce to $C|\bar\varphi|^2$. It is therefore an alternative self-consistent construction, which shares the logic of the model and whose solutions can be compared directly with those of the Schr\"odinger equation. The particle then moves in the effective potential
\begin{equation}
  U(x)=V(x)+C|\bar\varphi(x)|^2 ,
  \label{eq:U}
\end{equation}
which it modifies through its own wave; that is, in this closure the force $-\nabla V-C\nabla|\bar\varphi|^2$ replaces the force $-\nabla V-\nabla\Vw$ of Eq.~\eqref{eq:newton}, and the unknowns are a loop $\Gamma$ and a static wave $\bar\varphi$ that must fulfill three conditions: (a) $\Gamma$ is a periodic orbit of $H_U=p^2/2m+U$; (b) $\bar\varphi$ is the mean wave of $\Gamma$; and (c) $\Gamma$ fulfills Eq.~\eqref{eq:EBK}. This problem has been solved by iteration (steps 6--8 in Table~\ref{tab:protocol}; see Appendix~\ref{app:num} for details).

\begin{figure*}[t]
  \includegraphics[width=\textwidth]{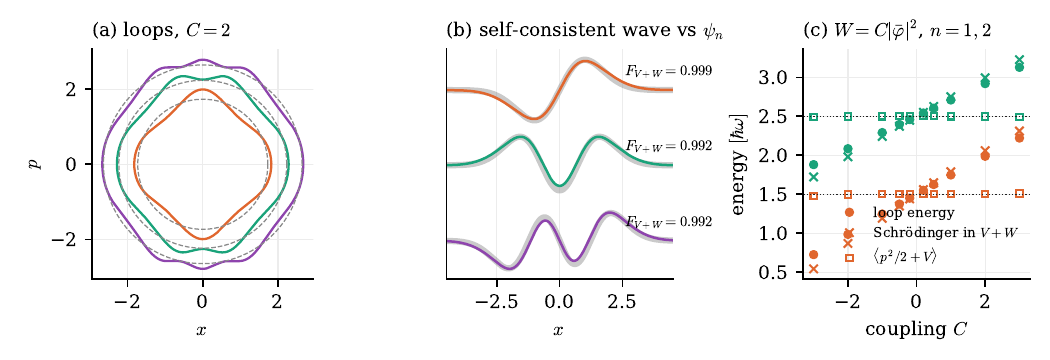}
  \caption{Stationary loop--wave--loop fixed point for the harmonic oscillator, with the effective potential $U=V+W$ and $W=C|\bar\varphi|^2$. (a) Self-consistent loops for $n=1$, 2, and 3 with $C=2$; the unperturbed classical orbits are shown in dashed line. (b) Self-consistent waves (color) compared with the eigenfunctions $\psi_n$ of the harmonic oscillator (gray); $F_{V+W}$ is the fidelity with the $n$-th eigenfunction of the Schr\"odinger equation in $U=V+W$. (c) Energy of the loop (circles), eigenvalue of Eq.~\eqref{eq:nls} (crosses) and mechanical energy (squares) as a function of $C$, for $n=1$ (orange) and 2 (green).}
  \label{fig:fixed}
\end{figure*}

All cases that we have studied with $n=0$--4 and $|C|\le3$ ($C=\pm0.2$, $\pm0.5$, $\pm1$, $\pm2$, $\pm3$) converge, while for strong coupling ($C=6$ and 12) the iteration does not converge, even with a slower mixing, and the wave loses its parity. The resulting waves are real, they have exactly $n$ nodes, and they approximate the $n$-th eigenfunctions $\psi_{U,n}$ of the Schr\"odinger equation in the self-consistent potential $U$,
\begin{equation}
  \Big[-\frac{\hbar^2}{2m}\nabla^2+U(x)\Big]\psi_{U,n}=E_{\rm Schr}\,\psi_{U,n} ,
  \label{eq:nls}
\end{equation}
with fidelities between 0.95 and 1.000, while the energies of the loops, $E_{\rm loop}$, coincide with the eigenvalues $E_{\rm Schr}$ within 0--4\% (see Fig.~\ref{fig:fixed}). That is, the loop and its wave share the same potential: the particle moves classically in $U$, which it modifies through its own wave, and the wave is, to a good approximation, the corresponding eigenfunction of the Schr\"odinger equation in that same potential. Since $U$ depends on $\bar\varphi$, Eq.~\eqref{eq:nls} with $\psi_{U,n}\simeq\bar\varphi$ is a self-consistent (Hartree or Gross--Pitaevskii-type) equation, which reduces to the Schr\"odinger equation in $V$ as $C\to0$. The picture that emerges, a particle that deforms the landscape in which it moves and is then guided by it, is the one that we will exploit in future work, where the potential is replaced by a geometry written by the particle.

The agreement between the energies can be made quantitative, which also clarifies the meaning of the small difference that remains. To first order in $C$, the Schr\"odinger eigenvalue in $U$ is shifted by the average of $W$ weighted with $|\psi_n|^2$, while a loop with fixed action is shifted by the time average of $W$ along the orbit, i.e., weighted with the classical density $\rho_{\rm cl}\propto1/|v|$ (Appendix~\ref{app:born}). Then,
\begin{equation}
  E_{\rm loop}-E_{\rm Schr}\simeq C\Big[\int\rho_{\rm cl}|\psi_n|^2\dd x-\int|\psi_n|^4\dd x\Big].
  \label{eq:born}
\end{equation}
For $n=0$ the bracket can be computed analytically, giving $e^{-1/2}I_0(\tfrac12)/\sqrt\pi-1/\sqrt{2\pi}=-0.0350$, with $I_0$ the modified Bessel function; for $C=0.2$ it predicts a difference of $-0.0070$, while we obtain $-0.0067$ numerically, and a similar agreement (within 5\%) is found for $n=1$--4. Therefore, the fixed point and the Schr\"odinger equation have the same potential and approximately the same eigenfunctions, and their eigenvalues only differ in the way in which the modification of the potential is sampled: in time, along a single loop, or with the weight $|\psi_n|^2$. This difference is of order $C$, and it vanishes when the back-action of the wave is weak. Moreover, Eq.~\eqref{eq:born} identifies precisely the ingredient that a single periodic orbit does not provide, namely the distribution of the particle according to $|\psi_n|^2$, i.e., the Born rule. This is a property of the statistics of the trajectories, and not of the wave, and it lies beyond the scope of this work.

\subsection{Quartic oscillator}\label{sec:quartic}

Let us consider next the one-dimensional pure quartic oscillator, $V=x^4$, with $m=\hbar=1$, which should not be confused with the two-dimensional coupled quartic oscillator of Refs.~\cite{Montes2019,Montes2021}. In this case the only natural changes in the model are the use of the frequency of each orbit, $\omega(E)=2\pi/T(E)$, in the Gouy term and in the width $\sigma^2=\hbar/m\omega(E)$; in the self-consistent dynamics, where the energy is not conserved, the Gouy frequency $\omega(H)$ is evaluated at the instantaneous mechanical energy, while the width is kept fixed at the value of the ground-state loop, $\sigma=0.83$. Since the orbits are not circles, no analytical solution is available, and the quantum eigenfunctions have been computed numerically. The results are robust with respect to the choice of the width: replacing $\sigma$ by $\lambda\sigma$, the fidelities of the mean waves at resonance with the eigenfunctions ($n=0$--3) remain above 0.97 for $0.7\le\lambda\le1.4$ and above 0.95 for $0.5\le\lambda\le2$, both for the harmonic and for the quartic oscillators.

\begin{figure*}[t]
  \includegraphics[width=\textwidth]{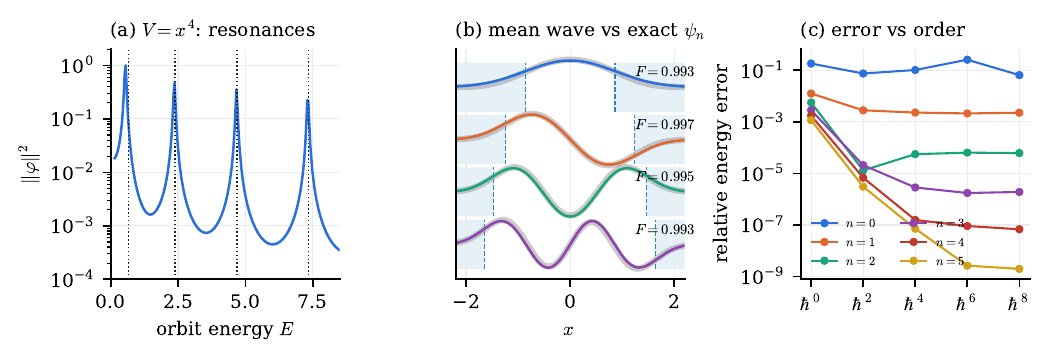}
  \caption{Pure quartic oscillator $V=x^4$. (a) Norm $\|\varphi\|^2$ of the mean wave created by prescribed classical loops, normalized to its maximum, as a function of their energy, for $\tau=30$; the vertical dotted lines mark the exact quantum energies. (b) Mean waves at the resonances in the long-memory limit (color) compared with the exact eigenfunctions (gray), for $n=0$--3. The blue shaded areas mark the classically forbidden regions, delimited by the turning points (vertical dashed lines). (c) Relative error of the energies given by the resonance condition with the phase per period corrected up to successive orders in $\hbar$ (Dunham series), for $n=0$--5.}
  \label{fig:quartic}
\end{figure*}

The results are shown in Fig.~\ref{fig:quartic}. As can be seen in panel (a), the mean waves exhibit again sharp resonances, which are located at the energies given by Eq.~\eqref{eq:EBK}. The corresponding mean waves, shown in panel (b) in the long-memory limit, reproduce the exact eigenfunctions with fidelities of 0.993, 0.997, 0.995, and 0.993 for $n=0$--3. When the full dynamics is considered, 30 particles with initial energies between 0.3 and 12 lock onto six levels ($\kappa=0.3$, $\tau=30$), at energies 0.579, 2.372, 4.677, and 7.320 for $n=0$--3, i.e., close to the resonances. These resonances are those of the semiclassical EBK quantization, i.e., 0.5463, 2.3636, 4.6705, and 7.3148, while the exact values are 0.6680, 2.3936, 4.6968, and 7.3357. The relative errors of the resonances are then $-18\%$, $-1.3\%$, $-0.56\%$, and $-0.28\%$, decreasing with $n$, as expected for a semiclassical rule. Notice that EBK is exact for the harmonic oscillator, which explains the exact results of Sec.~\ref{sec:HO}. Notice also that the eigenfunctions are reproduced much better than the energies: for the ground state, EBK misses the energy by 18\%, while the fidelity of the wave is 0.993. The shape of the mean wave results from the coherent superposition of the wavelets along the whole orbit, while the energy only depends on the phase accumulated per period.

Can these errors be corrected by modifying the wavelet? A scaling argument shows that no modification built only from classical magnitudes (width, chirp, or a Gouy phase depending on the local frequency) can do it. Indeed, for $V\propto|x|^k$ all orbits are rescaled copies of each other, a property already exploited in Ref.~\cite{Montes2019}, so that any classical phase per period is independent of the energy, while the required correction decreases with $n$. A term containing explicitly $\hbar$ is then needed. Let us remark that the aim of the following analysis is not to derive these terms, but to identify which corrections to the phase accumulated per period improve the semiclassical energies. They can be identified by writing $\psi=\exp(\hbar^{-1}\int y\,\dd x)$, which transforms the Schr\"odinger equation into the Riccati equation $\hbar y'+y^2=-p^2$, where the prime denotes $\dd/\dd x$. Expanding $y$ in powers of $\hbar$, one obtains a hierarchy of local functions $y_k(x,p)$ (Appendix~\ref{app:dunham}). The first one, $y_1=V'/2p^2$, gives the Maslov term already included in Eq.~\eqref{eq:phase}, the odd terms with $k\ge3$ are total derivatives, and the even ones can be added to the internal phase as local corrections,
\begin{equation}
  \dot\Theta=\frac{p^2}{m\hbar}-\omega_{\rm G}+\hbar\,G_2(x,p)+\hbar^3G_4(x,p)+\cdots,
\end{equation}
with $\omega_{\rm G}=\omega(E)/2$ the Gouy--Maslov rate of Eq.~\eqref{eq:phase} and $G_{2k}=-\ii\,y_{2k}\,\dot x$. Formally, the phase accumulated in one period then reproduces the Dunham series \cite{Dunham1932}. However, the functions $G_{2k}$ are singular at the turning points, where $p=0$ (for instance, $G_2\propto p^{-4}$), and their integrals along the real orbit diverge; in the Dunham series they are defined by contour integrals in the complex plane that enclose the turning points (Appendix~\ref{app:dunham}). Therefore, this analysis identifies corrections to the phase per period that improve the semiclassical energies, but not a regular local law that implements them along the real trajectory. For the harmonic oscillator, the contributions of all these terms to the phase per period vanish, so that Eq.~\eqref{eq:phase} is already complete. For the quartic oscillator, Fig.~\ref{fig:quartic}(c) shows the energies given by the resonance condition with the phase per period corrected up to successive orders. As can be seen, each order improves the energies by one or two digits for $n\ge2$, reaching relative errors of $10^{-5}$--$10^{-9}$ at order $\hbar^8$. However, the series is asymptotic, and the error of the ground state saturates at a few percent; its exact value would require a Borel resummation, as in the exact WKB analysis \cite{Voros1983}.

\subsection{Role of the medium: memory versus propagation}\label{sec:frozen}

We now examine in which sense the Schr\"odinger dynamics is contained in the model, and which properties of the medium are needed. For the harmonic oscillator, the wavelet emitted at the instant $s$ along the loop of energy $E$ is exactly (Appendix~\ref{app:exact})
\begin{equation}
  \xi_s=\pi^{1/4}\,e^{\ii Es/\hbar}\,e^{-\ii\hat Hs/\hbar}\ket{\alpha_0},
  \label{eq:heller}
\end{equation}
i.e., the coherent state $\ket{\alpha_0}$ centered at the initial point of the loop, evolved with the Schr\"odinger operator $\hat H$ during a time $s$, and multiplied by $e^{\ii Es/\hbar}$. As a consequence, the memory integral \eqref{eq:memory} is a regularized resolvent of $\hat H$ at the energy of the loop,
\begin{equation}
  \varphi(t)=\pi^{1/4}\,e^{\ii(E-\hat H)t/\hbar}\Big[\frac1\tau+\frac{\ii(E-\hat H)}{\hbar}\Big]^{-1}\ket{\alpha_0},
  \label{eq:resolvent}
\end{equation}
which, as a function of $E$, has resonances of width $\hbar/\tau$ at the eigenvalues of $\hat H$ (its poles lie at $E=E_m+\ii\hbar/\tau$), and, in the limit $\tau\to\infty$, the mean wave is Heller's energy filter of a coherent state, $\int e^{\ii(E-\hat H)s/\hbar}\ket{\alpha_0}\dd s$, a standard tool to obtain eigenstates from wave-packet dynamics \cite{Heller1981Acc}, which has also been used to build wave functions localized on periodic orbits \cite{Polavieja1994}. Covering an EBK-quantized orbit with coherent states is, in turn, a form of semiclassical quantization, which is exact for the harmonic oscillator. In this sense, the Schr\"odinger structure is certainly present in the model. The important point, however, is that no propagator is used: the evolution $e^{-\ii\hat Hs/\hbar}\ket{\alpha_0}$ is carried out by the particle itself, whose motion transports the wavelet along the classical orbit while its internal phase supplies the dynamical phase. The Schr\"odinger structure is therefore built by the trajectory and its internal phase, and the self-consistent dynamics drives the particle onto it from a broad range of initial conditions (Sec.~\ref{sec:locking}).

\begin{figure*}[t]
  \includegraphics[width=0.8\textwidth]{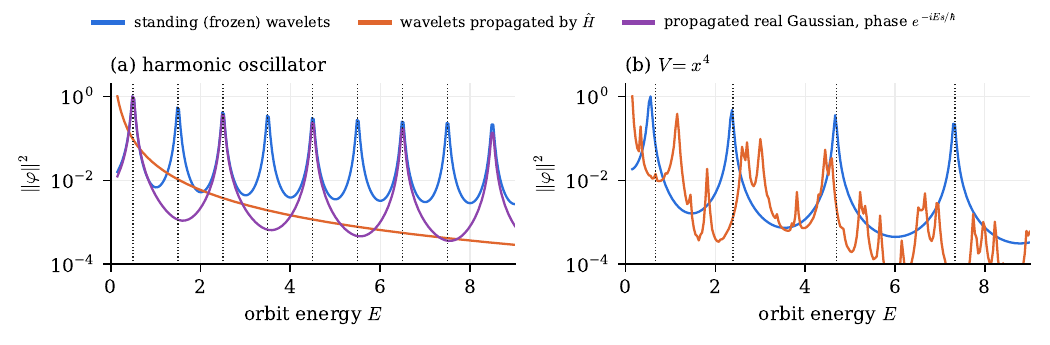}
  \caption{Norm $\|\varphi\|^2$ of the mean wave created by prescribed classical loops, normalized to its maximum for each curve, as a function of their energy, for wavelets stored in the medium with memory, as in Eq.~\eqref{eq:memory} (blue), wavelets propagated by the medium with the Schr\"odinger operator $\hat H$ (orange), and propagated Gaussian wavelets with a real profile and the phase $e^{-\ii Es/\hbar}$ (purple), for (a) the harmonic oscillator and (b) the pure quartic oscillator, with $\omega\tau=30$ ($\tau=30$ for the quartic oscillator). The vertical dotted lines mark the quantum energies.}
  \label{fig:frozen}
\end{figure*}

This interpretation has a consequence that can be tested. If the medium, in addition, propagates the wavelets with the Schr\"odinger operator of the potential, as in the source-driven Schr\"odinger equation of Refs.~\cite{Andersen2015,Bohr2016}, i.e., $\partial_t\varphi=-\ii\hat H\varphi/\hbar+\xi_t-\varphi/\tau$, the evolution is counted twice. In the harmonic oscillator, the propagation of each component $m$ adds a phase $e^{-\ii(m+\frac12)(t-s)}$, which cancels exactly the phase $e^{-\ii ms}$ due to the motion of the particle along the orbit. As a consequence, the resonance factor is the same for all $m$ and there is no selection of levels: the wavelets travel with the particle as a wave packet instead of building a stationary pattern. The numerical results are shown in Fig.~\ref{fig:frozen}. As can be seen, the propagated wavelets do not produce any discrete spectrum in the harmonic oscillator, and propagated Gaussian wavelets with a real profile (without the de Broglie plane wave) and the phase $e^{-\ii Es/\hbar}$ resonate only for even levels, with fidelities between 0.28 and 0.90. In the quartic oscillator, propagation produces peaks at energies which have no relation with the quantum spectrum. Therefore, for the wavelet and the internal phase considered here, the dynamical phase must be supplied only once, and in our model it is supplied by the particle, while the role of the medium is to store and superimpose, with memory, the contributions of the trajectory, as in the WD experiments \cite{Eddi2011}.

Let us stress that this does not mean that the mean wave is static. As discussed above, $\varphi(x,t)$ evolves continuously according to Eq.~\eqref{eq:memorydiff}: it builds up during the transient and it reshapes when the particle changes its orbit, while in the locked state the potential that it creates oscillates with the internal phase of the particle. The point is that its evolution is generated by the particle, in symbiosis with the trajectory, and not by a wave operator of the medium that already contains the potential. A medium that propagates the wave without any knowledge of the potential, and in which the particle itself writes the potential as a geometry, is a different possibility, which could go beyond the semiclassical level and which will be explored in future work.

\section{SUMMARY AND CONCLUSIONS}\label{sec:conclusions}

Summing up, in this paper we have shown that a particle that deposits complex wavelets, with the de Broglie wavelength and an internal phase that accumulates its action, on a medium with exponential memory, and that is driven by them through the same internal phase, builds by itself the eigenstates of the Schr\"odinger equation, without any wave equation being postulated.

For the harmonic oscillator, the construction is exact: the loops regenerate their waves only at the energies $E_n=(n+\frac12)\hbar\omega$, the corresponding waves are the Hermite functions, and the memory of the trajectory acts as the resolvent of the Schr\"odinger operator, with the particle carrying out the propagation. Moreover, the self-consistent dynamics locks onto these states from a broad range of initial conditions (all those that we have tested, except an unstable fixed point at the origin), and the locked state is a loop that regenerates the wave that sustains it. In a stationary closure of the cycle, the loop and its wave obey, to a good approximation, a Schr\"odinger equation in a potential that the particle modifies through its own wave, which reduces to the linear one for weak coupling, and whose eigenvalue the loop reproduces up to a small term that we have computed analytically. For the pure quartic oscillator, the eigenfunctions also emerge, and the energies are given by the EBK rule; we have identified higher-order corrections to the phase per period that improve the semiclassical resonance energies.

These results extend our previous work on WDs \cite{Montes2021}, where the mean wave of a walker on a periodic orbit displayed nodal patterns at a Bohr--Sommerfeld-like condition. Here, the complex wavelet with an internal phase turns these patterns into the quantum eigenfunctions, with a single action scale that is identified with $\hbar$. From the perspective of hydrodynamic quantum analogs, our results show that the generalized pilot-wave framework can reach the Schr\"odinger eigenproblem itself, and not only quantum-like behavior, while keeping its defining feature: a particle that creates, through its own trajectory, the wave that guides it, as in de Broglie's double-solution program.

This work opens several directions, which we are currently pursuing. First, the picture of a particle that modifies the potential in which it moves suggests replacing the potential by a geometry written by the particle on a medium that propagates without any knowledge of the potential, which could go beyond the semiclassical energies obtained here for the quartic oscillator. Second, time-dependent superpositions and the statistics of the trajectories that share a mean wave, from which the Born rule should emerge. And third, two-dimensional systems, such as the coupled quartic oscillator studied in Refs.~\cite{Montes2019,Montes2021}, where the periodic orbits that organize the semiclassical quantization of chaotic systems \cite{Gutzwiller1990} and the scars \cite{Heller1984,Polavieja1994} should play a central role, as well as several particles, where entanglement and Bell's theorem \cite{Bell1964} provide the natural benchmark.

\section*{DATA AVAILABILITY}
The data and the codes used to generate the figures of this paper are available from the author upon reasonable request.

\appendix

\section{DIFFERENTIAL FORM OF THE MEMORY}\label{app:leibniz}

In this Appendix we show that the memory integral \eqref{eq:memory} and the differential equation \eqref{eq:memorydiff} are equivalent. We use the Leibniz rule for the derivative of an integral whose upper limit and integrand both depend on $t$: if $f(s,t)$ is smooth and the integral converges,
\begin{equation}
  \frac{\dd}{\dd t}\int_{-\infty}^{t}f(s,t)\,\dd s=f(t,t)+\int_{-\infty}^{t}\frac{\partial f}{\partial t}(s,t)\,\dd s .
  \label{eq:leibnizrule}
\end{equation}
To see it, let $G(t)=\int_{-\infty}^tf(s,t)\,\dd s$. Then
\begin{equation*}
  \begin{aligned}
  G(t+h)-G(t)={}&\int_t^{t+h}f(s,t+h)\,\dd s\\
  &+\int_{-\infty}^{t}\big[f(s,t+h)-f(s,t)\big]\,\dd s .
  \end{aligned}
\end{equation*}
The first term is what enters through the upper limit, which moves, and it is $h\,f(t,t)+O(h^2)$. The second term is the change of the integrand in the interval that already existed, and it is $h\int_{-\infty}^t\partial_tf\,\dd s+O(h^2)$. Dividing by $h$ and taking $h\to0$ gives Eq.~\eqref{eq:leibnizrule}.

For the memory \eqref{eq:memory}, at a fixed position $x$, the integrand is $f(s,t)=\xi_s(x)\,e^{-(t-s)/\tau}$. The wavelet $\xi_s(x)$ depends on the emission instant $s$, through $x_s$, $p_s$ and $\Theta_s$, but not on the present time $t$, which only appears in the exponential kernel. Therefore,
\begin{equation*}
  f(t,t)=\xi_t(x),\qquad \frac{\partial f}{\partial t}(s,t)=-\frac1\tau f(s,t),
\end{equation*}
and Eq.~\eqref{eq:leibnizrule} gives
\begin{equation*}
  \begin{aligned}
  \partial_t\varphi(x,t)&=\xi_t(x)-\frac1\tau\int_{-\infty}^t\xi_s(x)\,e^{-(t-s)/\tau}\,\dd s\\
  &=\xi_t(x)-\frac{\varphi(x,t)}{\tau},
  \end{aligned}
\end{equation*}
which is Eq.~\eqref{eq:memorydiff}. The first term is the wavelet that the particle emits at the present instant, at its present position and with its present momentum and internal phase; the second one is the forgetting of the whole past wave at the rate $1/\tau$. Conversely, Eq.~\eqref{eq:memorydiff} is a linear equation at each $x$, whose solution with $\varphi\to0$ as $t\to-\infty$ is, by variation of constants, $\varphi(x,t)=\int_{-\infty}^te^{-(t-s)/\tau}\xi_s(x)\,\dd s$, i.e., Eq.~\eqref{eq:memory}.

Two remarks are in order. First, the equation closes only because the time derivative of the exponential kernel is proportional to the kernel itself. With a general kernel, $\partial_tf$ would not be proportional to $f$, and the whole history of the trajectory would be needed at each instant (sums of exponentials can still be handled with auxiliary fields). With the exponential kernel, instead, the whole history is summarized in the present wave $\varphi(x,t)$, which is what allows the integration of the self-consistent dynamics in time. And second, although Eq.~\eqref{eq:memorydiff} contains no spatial derivatives, the mean wave is not static: its time dependence is entirely generated by the motion of the particle, through the source term $\xi_t(x)$.

\section{MEMORY OF A LOOP: GEOMETRIC SERIES AND EBK RULE}\label{app:geom}

Let us assume that the particle moves on a closed orbit $\Gamma$ of period $T$. We first compare the wavelet emitted at the instant $s$ with the one emitted exactly $k$ periods before, at $s-kT$. Since the orbit is periodic, $x_{s-kT}=x_s$ and $p_{s-kT}=p_s$, while the internal phase gains $\Delta\Theta$ in each period, so that $\Theta_{s-kT}=\Theta_s-k\Delta\Theta$. Inserting these relations in Eq.~\eqref{eq:wavelet}, the Gaussian envelope and the plane wave are identical, and only the global phase changes,
\begin{equation}
  \xi_{s-kT}(x)=\xi_s(x)\,e^{-\ii k\Delta\Theta}.
  \label{eq:periodicity}
\end{equation}
That is, the wavelet emitted $k$ turns ago is the same wavelet, rotated by an angle $-k\Delta\Theta$. The phase gained in one period follows from Eq.~\eqref{eq:phase}: $\Delta\Theta=\hbar^{-1}\int_s^{s+T}(p^2/m)\,\dd s'-\omega T/2=\hbar^{-1}\oint_\Gamma p\,\dd x-\omega T/2$, since $p^2/m\,\dd s'=p\,\dd x$, which reduces to $\hbar^{-1}\oint_\Gamma p\,\dd x-\pi$ when $\omega T=2\pi$.

The argument that follows only uses the periodicity of the orbit and the fact that $\Delta\Theta$ is the same in every period, so that it holds for any $\Delta\Theta$.

We now split the past into intervals of length $T$,
\begin{equation*}
  (-\infty,t]=\bigcup_{k=0}^{\infty}I_k,\qquad I_k=\big(t-(k+1)T,\ t-kT\big],
\end{equation*}
where $I_0$ is the last period, $I_1$ the previous one, and so on. The memory integral \eqref{eq:memory} is the sum of the integrals over each interval, $\varphi=\sum_k\int_{I_k}\xi_s\,e^{-(t-s)/\tau}\dd s$. In the interval $I_k$ we change the integration variable to $u=s+kT$, which runs over the last period, $I_0=(t-T,t]$. Using Eq.~\eqref{eq:periodicity}, $\xi_{u-kT}=\xi_u\,e^{-\ii k\Delta\Theta}$, and $e^{-(t-u+kT)/\tau}=e^{-(t-u)/\tau}e^{-kT/\tau}$, so that
\begin{equation*}
  \int_{I_k}\xi_s\,e^{-(t-s)/\tau}\,\dd s=\big(e^{-T/\tau-\ii\Delta\Theta}\big)^k\,B_\tau(x,t),
\end{equation*}
with $B_\tau(x,t)=\int_{t-T}^t\xi_u(x)\,e^{-(t-u)/\tau}\,\dd u$ the wave created during the last period, which is the same for all $k$. Each past period thus leaves in the medium the same wave $B_\tau$, weakened by a factor $e^{-T/\tau}$ per period of age and rotated by an angle $-\Delta\Theta$, and the mean wave is the sum of all these copies,
\begin{equation*}
  \varphi(x,t)=B_\tau(x,t)\sum_{k=0}^\infty q^k,\qquad q=e^{-T/\tau-\ii\Delta\Theta}.
\end{equation*}

This is a geometric series with complex ratio $q$. Its partial sums, $S_K=\sum_{k=0}^Kq^k$, fulfill $S_K-qS_K=1-q^{K+1}$, i.e., $S_K=(1-q^{K+1})/(1-q)$. Since $|q|=e^{-T/\tau}<1$, $|q^{K+1}|\to0$ as $K\to\infty$, and the series converges to $1/(1-q)$, which gives Eq.~\eqref{eq:geom}. Notice that nothing in this argument requires $q$ to be real.

The resonance factor $|1-q|^{-1}$ is maximum when all the copies are parallel, i.e., when $e^{-\ii\Delta\Theta}=1$, which is Eq.~\eqref{eq:EBK}. Writing $\Delta\Theta=2\pi n+\epsilon$ and expanding for $T/\tau\ll1$ and small $\epsilon$, $1-q\simeq T/\tau+\ii\epsilon$, so that
\begin{equation*}
  \Big|\frac{1}{1-e^{-T/\tau-\ii\Delta\Theta}}\Big|^2\simeq\frac{1}{(T/\tau)^2+\epsilon^2},
\end{equation*}
which is a Lorentzian of height $(\tau/T)^2$ and half-width $T/\tau$: the longer the memory, the higher and sharper the resonances. Away from them, the copies form a spiral and the sum remains of order one.

Finally, at a resonance and for $\tau\gg T$, $e^{-(t-s)/\tau}\simeq1$ within the last period and $1-e^{-T/\tau}\simeq T/\tau$, so that
\begin{equation}
  \frac{\varphi(x,t)}{\tau}\ \xrightarrow[\tau\to\infty]{}\ \bar\varphi(x)=\frac1T\oint\xi_s(x)\,\dd s ,
  \label{eq:meanwave}
\end{equation}
which is the mean wave used in Sec.~\ref{sec:fixed}: the average of the wavelets over one period or, equivalently, the wave created by an ensemble of particles uniformly distributed in time along the loop. Away from the resonances, $\varphi$ remains bounded, and $\varphi/\tau\to0$.

\section{EXACT SOLUTION FOR THE HARMONIC OSCILLATOR}\label{app:exact}

\emph{The wavelet as a coherent state.} With $\sigma=1$, the wavelet \eqref{eq:wavelet} is $\xi_s(x)=\exp[-\frac12(x-x_s)^2+\ii p_sx-\ii p_sx_s+\ii\Theta_s]$. The coherent state centered at $(x_s,p_s)$, i.e., the eigenstate of the annihilation operator with eigenvalue $\alpha_s=(x_s+\ii p_s)/\sqrt2$, is $\braket{x}{\alpha_s}=\pi^{-1/4}\exp[-\frac12(x-x_s)^2+\ii p_sx-\frac{\ii}{2}x_sp_s]$, with the usual phase convention $\braket{0}{\alpha}=e^{-|\alpha|^2/2}$. Both functions have the same dependence on $x$, and their ratio is the constant $\pi^{1/4}\exp[\ii(\Theta_s-\frac12x_sp_s)]$, at any point of phase space. Along the classical orbit, the action is $S_s=Es+\tfrac12x_sp_s$, so that $\Theta_s=(E-\tfrac12)s+\tfrac12x_sp_s$, and the term $\frac12x_sp_s$ of the internal phase cancels exactly the phase of the coherent state, giving
\begin{equation}
  \xi_s=\pi^{1/4}e^{\ii(E-\frac12)s}\ket{\alpha_s},\qquad\alpha_s=\sqrt E\,e^{-\ii s}.
  \label{eq:wavelet_cs}
\end{equation}
Since $e^{-\ii\hat Hs}\ket{\alpha_0}=e^{-\ii s/2}\ket{\alpha_0e^{-\ii s}}$, this is Eq.~\eqref{eq:heller}.

\emph{Hermite components.} Using the expansion $\ket\alpha=e^{-|\alpha|^2/2}\sum_m\alpha^m\ket m/\sqrt{m!}$, which follows from $\hat a\ket\alpha=\alpha\ket\alpha$, we obtain
\begin{equation}
  \xi_s=\pi^{1/4}\sum_{m}c_m\,e^{\ii\delta_ms}\,\psi_m ,\qquad c_m=e^{-E/2}\frac{E^{m/2}}{\sqrt{m!}},
  \label{eq:wavelet_hermite}
\end{equation}
with $\delta_m=E-(m+\frac12)$. Each wavelet thus contains all the eigenfunctions $\psi_m$, with Poisson weights $c_m^2$ of mean $E$, but, from one wavelet to the next, the component $m$ rotates with the frequency $\delta_m$, i.e., the difference between the energy of the orbit and that of the level $m$. Only the component whose level coincides with the energy of the orbit does not rotate.

\emph{Memory of each component.} Inserting Eq.~\eqref{eq:wavelet_hermite} in Eq.~\eqref{eq:memory}, and exchanging the sum and the integral, which is allowed since the series converges absolutely and the kernel is integrable, we need the integral
\begin{equation*}
  \int_{-\infty}^te^{\ii\delta s}e^{-(t-s)/\tau}\,\dd s=e^{-t/\tau}\Big[\frac{e^{(1/\tau+\ii\delta)s}}{1/\tau+\ii\delta}\Big]_{-\infty}^{t}=\frac{e^{\ii\delta t}}{1/\tau+\ii\delta},
\end{equation*}
where the lower limit vanishes because $|e^{(1/\tau+\ii\delta)s}|=e^{s/\tau}\to0$. This gives Eq.~\eqref{eq:exact}. The modulus $|1/\tau+\ii\delta_m|^{-1}$ is the response of a damped oscillator driven with detuning $\delta_m$: it equals $\tau$ at resonance and $\simeq1/|\delta_m|$ far from it. Since $\delta_m=E-\hat H$ acting on $\psi_m$, Eq.~\eqref{eq:exact} can also be written in the operator form \eqref{eq:resolvent}. Over one period, $T=2\pi$, all the components rotate by the same angle modulo $2\pi$, $\delta_mT=\Delta\Theta-2\pi m$, so that the resonance condition $\delta_n=0$ coincides with that of the geometric series, $\Delta\Theta=2\pi n$.

\emph{Fidelity.} By orthonormality, $\braket\varphi\varphi=\sqrt\pi\sum_mc_m^2/(\tau^{-2}+\delta_m^2)$, and the fidelity with $\psi_n$ at $E=n+\tfrac12$, where $\delta_n=0$ and $\delta_m=n-m$, is
\begin{equation}
  F_n=\frac{|c_n|^2\tau^2}{\sum_m|c_m|^2/(\tau^{-2}+\delta_m^2)}\simeq1-\frac{1}{\tau^2}\sum_{m\ne n}\frac{|c_m|^2}{|c_n|^2(m-n)^2},
  \label{eq:fidelity}
\end{equation}
which gives $F_n=0.9994$, 0.9983, 0.9979, and 0.9977 for $n=0$--3 and $\omega\tau=30$. In the limit $\tau\to\infty$, the average of Eq.~\eqref{eq:wavelet_hermite} over one period, with $\delta_m=n-m$ an integer, cancels all components except $m=n$, and $\bar\varphi=\pi^{1/4}c_n\psi_n$ exactly.

\emph{Self-consistent dynamics.} Since the coherent-state form of the wavelet holds at any point of phase space, not only on the classical orbit, projecting Eq.~\eqref{eq:memorydiff} onto $\psi_m$, with $\varphi=\sum_ma_m(t)\psi_m$, gives the exact system of ordinary differential equations
\begin{equation}
  \dot a_m=\pi^{1/4}e^{\ii(\Theta_t-x_tp_t/2)}\,e^{-|\alpha_t|^2/2}\frac{\alpha_t^m}{\sqrt{m!}}-\frac{a_m}{\tau},
\end{equation}
with $\alpha_t=(x_t+\ii p_t)/\sqrt2$, which is integrated together with $\dot x=p$, $\dot p=-x-\nabla\Vw$ and $\dot S=p^2$.

\section{ENERGY FLOW}\label{app:flow}

In this Appendix we derive Eq.~\eqref{eq:flow}, with $m=\hbar=\omega=1$. The mechanical energy $H=\frac12p^2+V(x)$ changes because of the wave force: from Eq.~\eqref{eq:newton}, $\dot H=p\dot p+\nabla V\,\dot x=-p_t\,\nabla\Vw(x_t,t)$. This expression is exact, but its average is a small difference between large quantities, since $\nabla\Vw$ changes sign many times along the orbit. To rewrite it, we use the chain rule for the potential evaluated along the trajectory,
\begin{equation*}
  \frac{\dd}{\dd t}\Vw(x_t,t)=\nabla\Vw(x_t,t)\,\dot x_t+\partial_t\Vw(x_t,t),
\end{equation*}
so that
\begin{equation}
  \dot H=\partial_t\Vw(x_t,t)-\frac{\dd}{\dd t}\Vw(x_t,t).
  \label{eq:Hdot}
\end{equation}
That is, the particle only gains net energy because the potential changes in time while the particle is on it; if $\Vw$ did not depend on $t$, $H+\Vw$ would be conserved. The time average of the last term in Eq.~\eqref{eq:Hdot} vanishes, since it is the derivative of a bounded function: $\langle\dot f\rangle=\lim_{\mathcal T\to\infty}[f(\mathcal T)-f(0)]/\mathcal T=0$ if $|f|$ is bounded. Therefore,
\begin{equation*}
  \langle\dot H\rangle=\big\langle\partial_t\Vw(x_t,t)\big\rangle .
\end{equation*}

We now compute the partial derivative of Eq.~\eqref{eq:Vpsi} with respect to $t$ at fixed $x$. Two factors depend on $t$, the mean wave and the internal phase, and, since the real part is linear,
\begin{equation*}
  \partial_t\Vw=\frac\kappa\tau\Rea\Big[\partial_t\varphi\,e^{-\ii\Theta_t}-\ii\dot\Theta_t\,\varphi\,e^{-\ii\Theta_t}\Big].
\end{equation*}
Using Eq.~\eqref{eq:memorydiff}, $\partial_t\varphi=\xi_t-\varphi/\tau$, and the fact that $\dot\Theta_t$ is real,
\begin{equation*}
  \begin{aligned}
  \partial_t\Vw={}&\frac\kappa\tau\Rea\big[\xi_t(x)e^{-\ii\Theta_t}\big]-\frac{\kappa}{\tau^2}\Rea\big[\varphi e^{-\ii\Theta_t}\big]\\
  &+\frac\kappa\tau\dot\Theta_t\,\Ima\big[\varphi e^{-\ii\Theta_t}\big],
  \end{aligned}
\end{equation*}
where we have used $\Rea(-\ii z)=\Ima z$. We now evaluate this expression at the position of the particle, $x=x_t$, where the wavelet that is being emitted is simply $\xi_t(x_t)=e^{\ii\Theta_t}$ [see Eq.~\eqref{eq:wavelet}], so that $\Rea[\xi_t(x_t)e^{-\ii\Theta_t}]=1$. Introducing the wave seen by the particle in the frame of its internal phase, $Z(t)=\tau^{-1}\varphi(x_t,t)\,e^{-\ii\Theta_t}$, which is a dimensionless number of order one at resonance, since $\varphi\sim\tau$, we obtain
\begin{equation*}
  \partial_t\Vw(x_t,t)=\frac\kappa\tau\big(1-\Rea Z\big)+\kappa\,\dot\Theta_t\,\Ima Z .
\end{equation*}
Finally, from Eq.~\eqref{eq:phase}, $\dot\Theta=p^2-\frac12$, and averaging over time gives Eq.~\eqref{eq:flow}.

Along a prescribed loop of energy $E$, with the wave \eqref{eq:exact}, $Z$ is exactly periodic, so that the average can be computed over one period. For small $\kappa$, the energy changes slowly, and it obeys the averaged equation $\dd E/\dd t\simeq\langle\dot H\rangle(E)$. Its fixed points are the zeros of $\langle\dot H\rangle$, and those at which $\langle\dot H\rangle$ changes from positive to negative are stable: a particle below them gains energy, and a particle above them loses it. Near each resonance, keeping only the resonant component of Eq.~\eqref{eq:exact}, $Z\propto(1+\ii\delta\tau)^{-1}$ with $\delta=E-(n+\frac12)$, and the second term of Eq.~\eqref{eq:flow} takes the dispersive form $-b_n\delta\tau/(1+\delta^2\tau^2)$, with a coefficient $b_n>0$ that we have computed numerically, while the first one is a small positive background of order $\tau^{-1}$, which shifts the zero slightly above $n+\frac12$. The shift decreases as $\tau^{-2}$; for instance, for $n=0$ the zero is at $E=0.5302$, 0.5060, and 0.5014 for $\omega\tau=20$, 40, and 80, respectively.

\section{REAL WAVELETS}\label{app:real}

Let us consider a real wavelet of the Faraday type, $\xi_s(x)=g(x-x_s)$, with $g(y)=\cos(k_0y)$ and a fixed wave number $k_0$, which is the one-dimensional counterpart of the Bessel function of Eq.~\eqref{eq:WDwave} used in one-dimensional pilot-wave models \cite{Valani2022} (the argument below holds for any real $g$, e.g., with a Gaussian envelope). Such a wavelet depends on the emission instant $s$ only through the position $x_s$, so that along any closed orbit $\xi_{s-kT}=\xi_s$. Therefore, the argument of Appendix~\ref{app:geom} holds with $\Delta\Theta=0$ for all loops, and
\begin{equation*}
  \varphi(x,t)=\frac{B_\tau(x,t)}{1-e^{-T/\tau}}
\end{equation*}
for every energy. That is, all the loops are equally resonant, and the memory does not select any energy: the only energy dependence of the mean wave comes from the shape of $B_\tau$, which changes smoothly with $E$. The same conclusion holds for any wavelet without an internal phase, as far as the selection by interference between successive periods is concerned. This selection requires a phase that grows with the action of the orbit, so that successive periods interfere constructively only for particular energies. Numerically, in the harmonic oscillator, such wavelets (with $k_0=2$) produce no discrete spectrum, and the fidelities of their mean waves with the Schr\"odinger eigenfunctions are only $\approx0.2$.

\section{FIRST-ORDER SHIFT OF THE LOOP ENERGY}\label{app:born}

In this Appendix we derive Eq.~\eqref{eq:born}. In quantum mechanics, first-order perturbation theory gives the shift of the eigenvalue $n$ of $\hat H_0+W$ as the average of $W$ in the unperturbed state, $E_{\rm Schr}\simeq E_n+\int|\psi_n|^2W\,\dd x$; that is, $W$ is weighted with the Born density $|\psi_n|^2$.

For the loop, the action at energy $E$ in the potential $V+W$ is $A(E)=\oint\sqrt{2(E-V-W)}\,\dd x$. Expanding the square root to first order in $W$, $\sqrt{2(E-V)-2W}\simeq p_0-W/p_0$, with $p_0=\sqrt{2(E-V)}$, we obtain $A(E)\simeq A_0(E)-\oint W/p_0\,\dd x$. The EBK condition fixes $A(E)=2\pi(n+\frac12)=A_0(E_n)$. Writing $E=E_n+\Delta E$ and using $\dd A_0/\dd E=T$, we obtain
\begin{equation*}
  T\,\Delta E=\oint\frac{W}{p_0}\,\dd x=\oint W\,\dd t=T\int\rho_{\rm cl}\,W\,\dd x ,
\end{equation*}
where we have used $\dd x/p_0=\dd t$ and defined the classical density $\rho_{\rm cl}(x)=2/[T|p_0(x)|]$, normalized to one, which is proportional to the time spent by the particle around each position. Therefore, $E_{\rm loop}\simeq E_n+\int\rho_{\rm cl}W\,\dd x$: the particle samples the potential according to the time it spends at each position. Subtracting both shifts with $W=C|\psi_n|^2$ to first order gives Eq.~\eqref{eq:born}.

For $n=0$, $E=\frac12$, $\rho_{\rm cl}=1/(\pi\sqrt{1-x^2})$ and $|\psi_0|^2=e^{-x^2}/\sqrt\pi$. With $x=\cos\theta$, the first integral is $\pi^{-3/2}\int_0^\pi e^{-\cos^2\theta}\,\dd\theta=e^{-1/2}I_0(\frac12)/\sqrt\pi=0.36392$, where we have used $\cos^2\theta=\frac12(1+\cos2\theta)$ and $I_0(z)=\pi^{-1}\int_0^\pi e^{z\cos u}\dd u$. The second one is $\int|\psi_0|^4\dd x=\pi^{-1}\int e^{-2x^2}\dd x=1/\sqrt{2\pi}=0.39894$. The bracket is thus $-0.03502$.

\section{CORRECTIONS TO THE INTERNAL PHASE AND DUNHAM SERIES}\label{app:dunham}

With $y=\sum_k\hbar^ky_k$, the Riccati equation gives
\begin{equation}
  y_0=\ii p,\quad y_1=\frac{V'}{2p^2},\quad 2y_0y_k=-\Big(y_{k-1}'+\sum_{j=1}^{k-1}y_jy_{k-j}\Big),
\end{equation}
so that, for instance, $y_2=\ii(2p^2V''+5V'^2)/8p^5$. The condition that the wave is single valued gives the Dunham series, $\oint p\,\dd x+\sum_k\hbar^{2k}(-\ii)\oint_Cy_{2k}\,\dd x=2\pi\hbar(n+\frac12)$, where the integrals of the singular terms are computed along a complex contour $C$ enclosing the two turning points. Notice that the local functions $y_{2k}$ do not vanish for the harmonic oscillator (e.g., $y_2\ne0$); only their contour integrals do.

\section{NUMERICAL DETAILS}\label{app:num}

\emph{Prescribed loops.} The orbits have been integrated with an adaptive Runge--Kutta method (tolerances $10^{-11}$), and the mean waves computed by quadrature of Eq.~\eqref{eq:geom} on the grid $x\in[-7,7]$ (1401 points), with 1500--6000 points per period. The fidelity is defined as $F=|\braket{\psi}{\varphi}|^2/(\braket{\psi}{\psi}\braket{\varphi}{\varphi})$. Real wavelets, Gaussians without plane wave, internal phases without the Maslov term, Maslov jumps, and the potentials $\Vw\propto\Rea\varphi$ and $\Vw\propto|\varphi|^2$ have been studied in the same way.

\emph{Self-consistent dynamics.} The equations of Appendix~\ref{app:exact} have been truncated to $M=48$ Hermite functions and integrated with a fourth-order Runge--Kutta method with $\Delta t=0.025$, up to $\omega t=600$. The final energy is the time average of $H$ over the last 100 time units, and the fidelity is computed from the final coefficients $a_m$. With $M=24$ and 96, with $\Delta t=0.0125$, and with the integration time doubled, the locked energies of Table~\ref{tab:tau} change by less than $5\times10^{-4}$. The basins of Fig.~\ref{fig:basins} have been computed in the same way up to $\omega t=1500$, and the scaling with $\kappa$ and $\tau$ up to $\omega t=4000$. For the quartic oscillator, the wave has been stored on a grid ($x\in[-3.2,3.2]$, 481 points, $\Delta t=0.01$). The zeros of the energy flow have been located on a fine grid in $E$ with linear interpolation.

\emph{Fixed point.} We used a grid $x\in[-8,8]$ with 1601 points, cubic splines for $W$, bisection for the turning points and the energy, 4000 points for the loop, a Gouy term $-\pi s/T$ computed with the actual period $T$ of each loop, a mixing $W\leftarrow\frac12W+\frac12C|\bar\varphi|^2$, with $\bar\varphi$ normalized to unity at each iteration, and a tolerance of $10^{-7}$.

\emph{Quantum references.} The eigenfunctions have been computed by diagonalization in a basis of 220--500 harmonic-oscillator functions, converged to $10^{-11}$, and checked with finite differences.


\end{document}